\def\full{1} 

\ifnum\full=1
\documentclass[11pt]{llncs}

\else
\documentclass[10pt, runningheads]{llncs}
\usepackage{times}
\fi

\usepackage{makeidx}
\usepackage[dvips]{graphicx}
\usepackage{graphicx}
\usepackage{comment}

\usepackage{listings}
\usepackage{bm}
\usepackage{array}
\usepackage{url}
\usepackage{calc}
\usepackage{float}
\usepackage{latexsym}
\usepackage{rotating}
\DeclareGraphicsExtensions{.eps,.jpg,.png,.pdf}
\usepackage[usenames, dvipsnames]{xcolor}
\usepackage[sort,nocompress]{cite}
\usepackage{colortbl}
\usepackage{multirow}
\usepackage{lscape}
\usepackage{amsmath}
\usepackage{dsfont}

\usepackage{amsthm,amsfonts,amssymb}
\usepackage{hyperref}
\usepackage{pdflscape}

\usepackage{setspace}

\ifnum\full=1
\usepackage[margin=0.9in]{geometry}
\usepackage{fullpage}

\fi

\usepackage{enumitem}

\usepackage{tikz}
\usetikzlibrary{arrows,shapes}
\usetikzlibrary{plotmarks}

\definecolor{mycolor}{rgb}{0.6,0.3,0.95}

\newcommand{\N}{\mathbb{N}}

\newcommand{\F}{\mathbb{F}}

\newcommand{\matW}{\mathbf{W}}

\newcommand{\vece}{\mathbf{e}}

\newcommand{\BN}{\mathcal{B}_n}
\newcommand{\Bn}[1]{\mathcal{B}_{#1}}

\newcommand{\AI}{\mathsf{AI}}
\newcommand{\res}{\mathsf{res}}
\newcommand{\eres}{\mathsf{\mu res}}
\newcommand{\Eres}{\mathsf{E res}}

\newcommand{\Wsupp}[1]{\mathsf{Wsupp}_{#1}} 
\newcommand{\alter}[2]{{#1}^{#2}}

\newcommand{\EAe}{\equiv_{EA}}

\newcommand{\Ekn}[2]{\mathsf{E}_{#1,#2}}

\newcommand{\wt}[1]{W_{#1}}

\newcommand{\supp}{\mathsf{supp}}

\newcommand{\w}{\mathsf{w_H}}

\newcommand{\degg}{\mathsf{deg}}

\newcommand{\rank}{\mathsf{rank}}

\newcommand{\maj}[1]{\textsf{MAJ}_{#1}}

\newtheorem{Prop}{Property}

\usepackage{algorithm,algpseudocode}

\algnewcommand\algorithmicparfor{\textbf{par-for}}
\algdef{S}[FOR]{ParFor}[1]{\algorithmicparfor\ #1\ \algorithmicdo}
 
\newcommand{\ie}{\textit{i.e.} }
\newcommand{\eg}{\textit{e.g.} }

\title{Extended Resilience and Walsh-Support Constructions of Boolean Functions}

\author{
	\mbox{Pierrick M\'eaux\orcidID{0000-0001-5733-4341}}
}

\authorrunning{ P. M\'eaux}

\institute{
	University of Luxembourg, Luxembourg\\	\email{pierrick.meaux@proton.me}
}

\begin{document}
\setcounter{page}{1}

\maketitle

\begin{abstract}
	This article investigates how local modifications of Boolean functions affect their Walsh support and their resilience.
	We first analyze how small perturbations in the truth table of well-known functions, such as linear and majority functions, can produce new Walsh supports with controlled structure.
	These constructions yield functions with large Walsh co-supports, a necessary condition for achieving high resilience.
	In the second part, we introduce the notion of extended resilience, a generalization of the classical resilience concept that is invariant under extended affine equivalence.
	This definition provides a unified affine-invariant framework for studying resilience jointly with other cryptographic criteria such as nonlinearity, algebraic degree, and algebraic immunity.
	The results contribute to a deeper understanding of the geometry of the Walsh support and its impact on cryptographic robustness, and they advance the broader effort to determine whether Boolean functions can simultaneously attain optimal algebraic immunity and strong resilience.

\noindent
\end{abstract}



\section{Introduction}

Boolean functions from $\F_2^n$ to $\F_2$ play a central role in cryptography, coding theory, and discrete mathematics.
Their spectral behavior, captured by the Walsh transform, provides a unified framework for analyzing many cryptographic properties, including nonlinearity, correlation immunity, and resilience.
For a Boolean function $f$, the Walsh transform is defined as:
\[
\wt{f}(a)=\sum_{x \in \F_2^n} (-1)^{f(x) + a\cdot x}, \quad a \in \F_2^n,
\]
and its Walsh support $\Wsupp{f}=\{a \in \F_2^n \mid \wt{f}(a)\neq 0\}$ collects the spectral components on which $f$ is not orthogonal to affine functions.
A Boolean function is balanced if it takes the values $0$ and $1$ equally often, meaning that it is uncorrelated with the constant functions $0$ and $1$.
More generally, $f$ is said to be $t$-resilient if it is uncorrelated with every affine function that depends on at most $t$ input variables; in particular, balanced functions are exactly the $0$-resilient ones. 
The concept of resilience, introduced by Siegenthaler in the study of correlation attacks~\cite{Siegenthaler84}, remains one of the main criteria used in the analysis of Boolean functions for cryptographic applications.

The geometry of the Walsh support is closely related to the resilience of a Boolean function.
Since a Boolean function is t-resilient if and only if its Walsh transform vanishes on all vectors of Hamming weight at most t, resilience is precisely the largest integer t such that the Hamming ball of radius t centered at the origin is contained in the complement of the Walsh support.
Hence, the structure of the Walsh support not only determines resilience but also provides insight into whether affine-equivalent functions may achieve improved resistance to correlation attacks.
This connection between the geometry of the Walsh support and resilience was highlighted in~\cite{DCC:DupMeaRos23},
which investigated Boolean functions combining optimal algebraic immunity with high resilience—motivated by their potential application to Goldreich’s PseudoRandom Generator~\cite{Goldreich00}.
In that work, geometric arguments on the Walsh support were used to prove the nonexistence of $1$-resilient functions within the affine-equivalence class of majority functions with an odd number of variables.
More broadly, a deeper understanding of the Walsh support may lead 
to new constructions of functions that jointly achieve optimal 
algebraic immunity and strong resilience, addressing an open problem 
in Carlet's book~\cite{Carlet20}.
The importance of these two properties is illustrated by the security
analysis of Goldreich's PRG in $\mathrm{NC}^0$, where each output bit 
depends on a constant number of input variables, as studied 
in~\cite{STOC:AppLov16,AC:CDMRR18,IEEE:YGJL22,EC:Unal23,eprint:DanMeaUna26,eprint:WWLM26}.
The existence of a secure PRG in $\mathrm{NC}^0$ would have major 
implications for theoretical cryptography, including the construction 
of indistinguishability obfuscation~\cite{STOC:JaiLinSahS21}.

Although the Walsh spectrum plays a decisive role in evaluating these parameters, relatively few works have investigated its structure directly.
Two main lines of research can be distinguished: studies on plateaued functions and those on the possible cardinalities of Walsh supports.
Plateaued functions are Boolean functions whose Walsh spectrum takes exactly three distinct values, thereby generalizing the concept of bent functions.
They have been extensively studied over the past two decades (see, for example,~\cite{ICICS:ZheZha99,FSE:CarPro03,SETA:Mesnager14}),
yet the geometry of the Walsh support itself has only recently been used to characterize such functions~\cite{IEEE:HPWZ19}
and to analyze spectra with a small number of distinct values~\cite{IEEE:HodHorPas20,IEEE:WanFu22}.
Concerning the possible cardinalities of Walsh supports, early studies by Pei and Qin~\cite{INDO:PeiQin00} and by Carlet and Mesnager~\cite{eprint:CarMes04}
determined the attainable sizes for small $n$ (up to $5$) and examined particular cases such as $\F_2^n\setminus\{0\}$ for all $n$.
Lou and Wang~\cite{IEEE:LouWang24} subsequently resolved the remaining open cases of cardinality $2^n-1$ for $n\in[7,9]$.
More recently,~\cite{CCDS:JauMea26} completely characterized the possible Walsh-support cardinalities for every $n$, together with geometric descriptions of supports of various sizes, while~\cite{eprint:CarMeaBro26} revisited the extremal case of a unique Walsh zero, providing new infinite constructions together with a recursive construction and alternative proofs of the non-existence in small dimensions.
While these works investigate which Walsh supports can occur, the present paper focuses instead on how the Walsh support evolves under local modifications of Boolean functions.

The present paper continues this line of investigation by exploring how local alterations of Boolean functions affect their Walsh support and, consequently, their resilience.  
In the first part, we study how modifying a small number of entries in the truth table of known functions, such as linear or majority functions, produces new Walsh supports with controlled structures.  
We focus in particular on perturbations over small sets or affine subspaces and show that, starting from the majority function, targeted alterations can yield functions with large Walsh co-supports,  
a necessary condition for achieving high resilience. 
In the second part, we introduce and study extended resilience,
defined as the maximum resilience attainable within an extended
affine (EA) equivalence class.
This notion extends a criterion suggested in the open questions
of~\cite{DCC:DupMeaRos23} in the context of affine equivalence.
We establish bounds on this parameter based on the cardinality
and geometry of the Walsh support.
By considering resilience at the level of equivalence classes,
we aim to provide a framework for jointly studying resilience
and other cryptographic parameters invariant under affine
equivalence, such as nonlinearity, algebraic degree, and
algebraic immunity.

Overall, this work deepens the understanding of the relationship 
between the geometry of the Walsh support and the cryptographic 
robustness of Boolean functions.
It presents methods to construct and analyze Walsh supports through 
controlled truth-table modifications and studies their implications 
for extended resilience.
Beyond their intrinsic theoretical interest, these results contribute 
to the study of the trade-off between algebraic immunity and resilience, 
as formulated by the conjectures $C_\ell$ in~\cite{DCC:DupMeaRos23}.
Conjecture $C_\ell$ states that, for every $0\leq k\leq\ell$ 
and $n>k+1$, there exists an $n$-variable Boolean function $f$ 
such that
\[
\res(f)=k,\qquad
\AI(f)=
\min\left(\left\lceil\frac n2\right\rceil,n-k-1\right).
\]
In particular, Conjecture $C_\infty$ is equivalent to the existence 
of dahus for every $n\geq3$, where a dahu in $n$ variables is a 
Boolean function with optimal algebraic immunity and resilience 
order $n-\lceil n/2\rceil-1$. 
The study of the geometry of Walsh supports developed in this work
provides new tools to investigate these conjectures and, more
generally, the interplay between algebraic immunity and resilience.

\section{Preliminaries}

In this section, we recall standard definitions and properties of Boolean functions, their Walsh spectra, and resilience. 
For a more comprehensive introduction to Boolean functions and their cryptographic parameters, we recommend consulting the book by Carlet~\cite{Carlet20}.
We also introduce notations and results that will be used throughout the paper, including the notion of altered functions and their effect on the Walsh support. 
We denote by $\Ekn{k}{n}$ the set of $n$-bit vectors of Hamming weight $k$, and by $[a,b]$ the set of integers between $a$ and $b$ included.

\subsection{Boolean functions and cryptographic criteria}

We start by recalling the basic notions related to Boolean functions.

\begin{definition}[Boolean Function]\label{def:bool_f}
	A Boolean function $f$ in $n$ variables is a mapping from $\F_2^n$ to $\F_2$. 
	The set of all such functions is denoted by $\BN$.
\end{definition}

Balancedness is one of the simplest criteria used to ensure good statistical properties.

\begin{definition}[Balancedness]\label{def:balancedness}
	A Boolean function $f \in \BN$ is said to be balanced if $|\supp(f)| = 2^{n-1} = |\supp(f+1)|$.
\end{definition}

A central tool to study Boolean functions is the Walsh transform, which provides a spectral characterization of nonlinearity, correlation immunity, and other key properties.

\begin{definition}[Walsh Transform and Walsh Support]\label{def:walsh_transform}
	Let $f \in \BN$. 
	Its Walsh transform at $a \in \F_2^n$ is defined as:
	\[
	\wt{f}(a) = \sum_{x \in \F_2^n} (-1)^{f(x) + a \cdot x},
	\]
	where $a \cdot x$ denotes the inner product between $a$ and $x$. The set of points where $\wt{f}(a) \ne 0$ is called the Walsh support of $f$, and is denoted by $\Wsupp{f}$.
\end{definition}

The notion of resilience can then be expressed in terms of zeros of the Walsh transform.

\begin{definition}[Resilience]\label{def:res}
	A Boolean function $f \in \Bn{n}$ is said to be $t$-resilient if $\wt{f}(a)=0$ for all $a \in \F_2^n$ such that $0 \le \w(a) \le t$. 
	The resilience order of $f$ is the largest such $t$, denoted $\res(f)$. 
	By convention, $\res(f) = -\infty$ if $f$ is unbalanced.
\end{definition}

The following well-known property connects the two concepts.

\begin{Prop}[Walsh Transform and Resilience, \eg ~\cite{Carlet20}]\label{prop:wtandres}
	Let $f \in \Bn{n}$. 
	Then $f$ is $k$-resilient if and only if $\wt{f}(a)=0$ for all $a$ of Hamming weight at most $k$. 
	Moreover, a $k$-resilient function $f$ has resilience order
	exactly $k$ if and only if there exists $a\in E_{k+1,n}$
	such that $\wt{f}(a)\neq 0$.
\end{Prop}

To study properties preserved under transformations, we now recall the notion of extended affine equivalence.

\begin{definition}[Extended Affine Equivalence]\label{def:EA}
	Let $f,g \in \Bn{n}$. 
	We say that $f$ and $g$ are Extended Affine (EA) equivalent if there exist a linear automorphism $L$ of $\F_2^n$, vectors $a,b \in \F_2^n$, and $c \in \F_2$ such that
	\[
	g(x) = f(a + L(x)) + b \cdot x + c.
	\]
	In this case, we write $f \EAe g$. 
	If $b = 0_n$, the functions are said to be affine equivalent.
\end{definition}

EA equivalence preserves the structure of the Walsh spectrum up to affine transformations, as summarized below.

\begin{Prop}[\cite{eprint:CarMes04}, Section~3.1]\label{prop:affinewalsh}
	Let $f,g \in \Bn{n}$ such that $g(x) = f(a + L(x)) + b \cdot x + c$. 
	Then
	\[
	\wt{g}(u) = (-1)^{a \cdot {L^T}^{-1}(u+b) + c} \, \wt{f}\bigl({L^T}^{-1}(u+b)\bigr),
	\]
	and consequently, 
	\[
	\Wsupp{g} = b + L^T(\Wsupp{f}),
	\]
	where $L^T$ denotes the adjoint operator of $L$, \ie, the unique automorphism of $\F_2^n$ satisfying $x \cdot L(y) = L^T(x) \cdot y$ for all $x,y \in \F_2^n$.
\end{Prop}

\subsection{Functions with known Walsh support and altered functions}

We recall here the Walsh supports of standard Boolean functions that will serve as a starting point for our constructions. 
The Walsh spectrum of majority functions, and more generally threshold functions have been studied in different work \eg~\cite{DCC:DalMaiSar06,IEEE:CarMea21}.

\begin{Prop}[Functions with known Walsh support]\label{prop:usualFunctions}
	Let $n \in \N$. 
	The Walsh supports of the following functions are known:
	\begin{itemize}
		\item \textbf{Affine functions.} 
		For $f(x) = b \cdot x + \varepsilon$ with $b \in \F_2^n \setminus \{0_n\}$ and $\varepsilon \in \F_2$, we have $\wt{f}(a) = (-1)^{\varepsilon} 2^n \delta_b(a)$, where $\delta_b$ denotes the indicator function of $b$. 
		Thus, $\Wsupp{f}$ is a singleton whenever $f$ is nonconstant affine.
		\item \textbf{Majority functions.} 
		Let $\maj{n}$ be the $n$-variable majority function, defined by $\maj{n}(x) = 0$ if $\w(x) \le \lfloor n/2 \rfloor$ and $1$ otherwise. 
		For odd $n = 2t+1$, its Walsh support and coefficients are given by:
		\[
		\Wsupp{\maj{2t+1}} = \{a \in \F_2^{2t+1} \mid \w(a) \equiv 1 \pmod{2}\},
		\]
		and
		\[
		\wt{\maj{2t+1}}(a) =
		\begin{cases}
		0, & \text{if } \w(a) \equiv 0 \pmod{2}, \\[3pt]
		(-1)^{\frac{\w(a)-1}{2}} 2 \binom{2t}{t} \binom{t}{(\w(a)-1)/2} \binom{2t}{\w(a)-1}^{-1}, & \text{if } \w(a) \equiv 1 \pmod{2}.
		\end{cases}
		\]
	\end{itemize}
\end{Prop}


We next recall how altering a Boolean function on a small set of inputs modifies its Walsh transform. 
This notion will play a central role in the construction of functions with specific Walsh support properties.

\begin{definition}[Altered functions]\label{def:altered}
	Let $f \in \Bn{n}$ and $S \subseteq \F_2^n$. 
	We define the altered function $\alter{f}{S}$ as:
	\[
	\alter{f}{S}(x) =
	\begin{cases}
	f(x), & \text{if } x \notin S, \\[3pt]
	f(x) + 1, & \text{if } x \in S.
	\end{cases}
	\]
\end{definition}

The following proposition provides a direct relation between the Walsh transforms of $f$ and its altered version.

\begin{proposition}[Altered function and Walsh transform]\label{prop:alteredWalsh}
	Let $f \in \Bn{n}$ and $S \subseteq \F_2^n$. 
	For all $a \in \F_2^n$, the Walsh transform of $\alter{f}{S}$ is given by:
	\[
	\wt{\alter{f}{S}}(a) = \wt{f}(a) - 2 \sum_{u \in S} (-1)^{f(u) + a \cdot u}.
	\]
\end{proposition}

\section{Construction of Walsh support by altering known functions}\label{sec:alterF}
In this section, we study how controlled modifications of a Boolean function’s truth table influence its Walsh spectrum.
The objective is to deepen our understanding of the possible shapes of Walsh supports, with the long-term goal of constructing functions that combine optimal algebraic immunity with high resilience. 
We analyze how modifying the function on small subsets or affine spaces can produce Walsh supports with controlled structures. 
In particular, starting from the majority function, we demonstrate how targeted perturbations can yield functions with large Walsh co-supports—a necessary condition for achieving strong resilience.

\subsection{Altering linear functions over a vector space}


We begin by analyzing the simplest case of alteration, where the initial function is linear and the modification set $S$ is a vector space. 
This setting allows for a complete characterization of the resulting Walsh spectrum, as the linear structure of both $f$ and $S$ makes the computation of the altered spectrum explicit. 
In particular, we show that the dimension of $S$ directly determines both the size and the geometry of the Walsh support of the altered function. 
To describe the nonzero Walsh coefficients, we use the
notation $m\times w$ to indicate that the coefficient $w$
occurs with multiplicity $m$.

\begin{proposition}[Linear function altered over a vector space]\label{prop:linearPertVectorSpace}
	Let $n \in \mathbb{N}$, $n\ge 2$, 
	$f \in \mathcal{B}_n$ be a non-constant linear function $f(x)=b \cdot x$, and $S$ a vector space of dimension $k \in [0,n]$. 
	Then:
	\[
	|\Wsupp{\alter{f}{S}}|=
	\begin{cases}
	2^n, & \text{if } k=0;~\Wsupp{\alter{f}{S}}=\mathbb{F}_2^n,~\text{with structure } (1\times(2^n-2);\ 2^n-1\times(-2));\\[3pt]
	2^{n-k}, & \text{if } k\in[1,n-2];~\text{a flat of dimension } n-k,~\text{with structure }\\
	& (1\times(2^n-2^{k+1});\ 2^{n-k}-1\times(-2^{k+1}));\\[3pt]
	1, & \text{if } k=n-1;~\Wsupp{\alter{f}{S}}~\text{is a singleton, structure } (1\times(-2^n));\\[3pt]
	1, & \text{if } k=n;~\Wsupp{\alter{f}{S}}~\text{is a singleton, structure } (1\times(-2^n)).
	\end{cases}
	\]
\end{proposition}

\begin{proof}
	
	First, we rewrite the expression of $\wt{\alter{f}{S}}(a)$ for $f=b\cdot x$ using Property~\ref{prop:usualFunctions} and Proposition~\ref{prop:alteredWalsh}:
	\[\wt{\alter{f}{S}}(a)= 2^n \delta_b(a) - 2 \sum_{u \in S} (-1)^{b \cdot u+a\cdot u}= 2^n \delta_b(a) - 2 \sum_{u \in S} (-1)^{(a+b)\cdot u}.\]
	Since for a vector space $V$ we have: 
	\[\sum_{v\in V} (-1)^{c\cdot v}=\left\{ \begin{array}{l l}
	|V| &  \text{ if } c \in V^\perp, \\
	0&  \text{ otherwise},
	\end{array} \right.\]
	where $V^\perp$ denotes the orthogonal of $V$, $\{w\in \F_2^n\, | \,\forall v\in V, v\cdot w=0\}$, it allows to determine the value of $\wt{\alter{b \cdot x}{V}}(a)$:
	\begin{itemize}
		\item When $a=b$, $a+b=0$ hence $a+b \in V^\perp$ and $\wt{\alter{b\cdot x}{V}}(a)= 2^n - 2|V|=2^n-2^{k+1}$;
		\item when $a \in \{V^\perp +b\} \setminus \{b\}$ then $a+b \in V^\perp$ and $\wt{\alter{b\cdot x}{V}}(a)= - 2|V|=-2^{k+1}$;
		\item when $a\not \in \{V^\perp +b\}$ then $a+b \not \in V^\perp$ and $\wt{\alter{b\cdot x}{V}}(a)= \wt{b\cdot x}(a)=0$.
	\end{itemize}
	Therefore, it gives the following Walsh supports depending on the value of $k$: 
	\begin{itemize}
		\item When $k=0$, $V=\{0_n\}$ hence $V^\perp=\F_2^n$ and there are no elements not included in $V^\perp +b$, therefore $|\Wsupp{\alter{b\cdot x}{V}}|=2^n$, the value in $b$ is $2^n-2$ and $-2$ elsewhere;
		
		\item when $k\in[1,n-2]$, $V^\perp +b$ is a flat of dimension $n-k$, hence $|\Wsupp{\alter{b\cdot x}{V}}|=2^{n-k}$, the value in $b$ is $2^n-2^{k+1}$ and $-2^{k+1}$ for the other elements of the support;
		
		\item when $k=n-1$, the value in $b$ is $2^n-2\cdot  2^{n-1}=0$ which removes $b$ from the Walsh support therefore the Walsh support is reduced to $V^\perp+b \setminus \{b\}$ which corresponds to the singleton $\{b+c\}$,
		where $c$ is the unique nonzero element of $V^\perp$, therefore $|\Wsupp{\alter{b\cdot x}{V}}|=1$ and $\alter{(b\cdot x)}{V}$ is another affine function by Property~\ref{prop:usualFunctions};
		

		\item when $k=n$, $V^\perp=\{0_n\}$ then $\Wsupp{\alter{b\cdot x}{V}}=\{b\}$ hence $|\Wsupp{\alter{b \cdot x}{V}}|=1$ and the value in $b$ is $2^{n}-2^{n+1}=-2^n$, which corresponds to the affine function $b\cdot x + 1$.
	\end{itemize}
	
\end{proof}

Proposition~\ref{prop:linearPertVectorSpace} shows that one can construct functions whose Walsh support has size $2^k$ for any $k \in \{0\} \cup [2,n]$. 
All these supports are affine flats, illustrating how modifying a linear function over a vector space yields structured and easily predictable Walsh spectra.

\begin{remark}
	Preserving the Walsh spectrum over a flat when perturbing over a vector space is a property that actually extends beyond linear functions. 
	By arguments similar to those in the proof of Proposition~\ref{prop:linearPertVectorSpace}, any function $f$ that is affine over a vector space $V$ (\ie $f(x)=b\cdot x+\varepsilon$) satisfies 
	$\wt{\alter{f}{V}}(a)=\wt{f}(a)$ for all $a \not  \in V^\perp + b$.
\end{remark}

\subsection{Altering balanced functions over a small set}

We now turn to the more general case of balanced functions. 
In this setting, we consider perturbations on 
sets containing equally many elements from the support and co-support of $f$, allowing us to study how such small modifications influence the Walsh spectrum.





\begin{proposition}\label{prop:alteredWalshBalanced}
	Let $f\in \Bn{n}$ and $U,V\subseteq \F_2^n$, such that
	$|U|=|V|$, $U\subseteq \supp(f+1)$, $V\subseteq \supp(f)$,
	and $S=U\cup V$.
	For all $a\in \F_2^n$ the Walsh transform in $a$ of $\alter{f}{S}$ is given by:
	\[\displaystyle \wt{\alter{f}{S}}(a)=\wt{f}(a) - 2 \left(\sum_{u \in U} (-1)^{a\cdot u}- \sum_{v \in V} (-1)^{a\cdot v} \right),\]
	and $\wt{\alter{f}{S}}(a)=\wt{f}(a)$ if and only if $\displaystyle \sum_{u\in U} (-1)^{a \cdot u} =\sum_{v\in V} (-1)^{a \cdot v}$.
\end{proposition}
\begin{proof}
	
	The expression of the Walsh transform in $a$ comes from the expression of Proposition~\ref{prop:alteredWalsh}, using that in this case $f(u)=0$ and $f(v)=1$. 
	
\end{proof}




\begin{example}
	When $|U|=1$, the condition for $\wt{\alter{f}{S}}(a)$ and $\wt{f}(a)$ to be equal reduces to $a\cdot u = a\cdot v$, 
	that is, $a\cdot (u+v)=0$. 
	Since $u$ and $v$ are distinct by definition, this means that the Walsh transforms of $f$ and $\alter{f}{S}$ coincide on exactly $2^{n-1}$ points, corresponding to the orthogonal space of $(u+v)$.
	
	Note that fixing $u=0_n$ makes $S$ a one-dimensional vector space. 
	If $f$ is also taken to be linear, this case corresponds to a particular instance of Proposition~\ref{prop:linearPertVectorSpace}.
\end{example}





We now focus on perturbations where $S$ is not a vector space but rather a small set. 
Such perturbations make it possible to construct functions whose Walsh supports have cardinalities that differ from powers of two.

\begin{proposition}[Balanced function altered over a balanced small set]\label{prop:PerturbationSmallSize}
	Let $n \in \mathbb{N}^*$ and $f \in \mathcal{B}_n$ be balanced. 
	For $d \in [1,\lfloor n/2 \rfloor]$, let $u_1,\ldots,u_d$ and $v_1,\ldots,v_d$ be $2d$ linearly independent vectors satisfying 
	$f(u_i)=0$ and $f(v_i)=1$ for all $i \in [1,d]$. 
	We denote $U=\{u_1,\ldots,u_d\}$, $V=\{v_1,\ldots,v_d\}$, and $S=U\cup V$.	
	Then, the Walsh transforms of $f$ and $\alter{f}{S}$ coincide on exactly:
	\[
	2^{n-2d}\binom{2d}{d}
	\]
	elements of $\mathbb{F}_2^n$.
\end{proposition}






\begin{proof}
	Let $M$ be the matrix of size $2d \times n$ whose first $d$ rows are the vectors $u_i$ and whose last $d$ rows are the vectors $v_i$. 
	Since the $2d$ vectors are linearly independent, $M$ has rank $2d$, and the linear map 
	\[
	\mathbb{F}_2^n \longrightarrow \mathbb{F}_2^{2d}, \quad x \longmapsto Mx,
	\]
	is surjective and each element of $\mathbb{F}_2^{2d}$ has exactly $2^{n-2d}$ preimages in $\mathbb{F}_2^n$.
	
	According to Proposition~\ref{prop:alteredWalshBalanced}, the Walsh coefficients of $f$ and $\alter{f}{S}$ are equal in $a$ if and only if
	\[
	\sum_{u\in U} (-1)^{a\cdot u} = \sum_{v\in V} (-1)^{a\cdot v},
	\]
	which is equivalent to the following equality over the integers:
	\[
	\sum_{u\in U} a\cdot u = \sum_{v\in V} a\cdot v.
	\]
	By construction, the first $d$ coordinates of the vector $M a$ correspond to the scalar products $a\cdot u_i$, and the last $d$ coordinates correspond to the values $a\cdot v_i$. 
	Therefore, the two sums above are equal if and only if the first and second halves of $M a$ have the same Hamming weight.
	
	Since there are $\binom{d}{i}$ vectors in $\mathbb{F}_2^d$ of Hamming weight $i$, the number of vectors in $\mathbb{F}_2^{2d}$ whose first and last $d$ coordinates have the same weight is 
	\[
	\sum_{i=0}^d \binom{d}{i}^2=\binom{2d}{d},
	\]
	by Vandermonde's convolution.
	Combining this with the $2^{n-2d}$ preimages for each vector in $\mathbb{F}_2^{2d}$, we conclude that
	\[
	2^{n-2d}\binom{2d}{d}
	\]
	elements of $\mathbb{F}_2^n$ satisfy $\wt{f}(a)=\wt{\alter{f}{S}}(a)$.
\end{proof}

This result is sufficient to construct functions whose Walsh supports have a cardinality that is not a power of two.

\begin{proposition}\label{prop:CardinalNotFlat}
	Let $d \in \mathbb{N}^*$. 
	For all $n \ge 2d$ and $(d,n) \neq (1,2)$,
	there exists a function $f \in \mathcal{B}_n$ such that
	\[
	|\Wsupp{f}| = 2^n - 2^{n-2d}\binom{2d}{d}.
	\]
\end{proposition}

\begin{proof}
	The result follows by applying Proposition~
	\ref{prop:PerturbationSmallSize} to linear functions.
	
	As recalled in Property~\ref{prop:usualFunctions}, the Walsh
	support of a non-constant linear function $b\cdot x$ is the
	singleton $\{b\}$, and its Walsh coefficient satisfies
	$\wt{b\cdot x}(b)=2^n$.
	Since $b$ is not the all-$0$ vector, we can find an invertible matrix $M \in \F_2^{n \times n}$ such that $M \cdot b = (0_d,1_{n-d})$. 
	The first $2d$ rows of $M$ are linearly independent; the first $d$ rows define the vectors $u_i$, and the following $d$ rows define the vectors $v_i$, all satisfying the conditions of Proposition~\ref{prop:PerturbationSmallSize}.
	
	Applying Proposition~\ref{prop:PerturbationSmallSize} to
	$f=b\cdot x$ and $S=U\cup V$, we obtain that the Walsh
	transforms of $f$ and $\alter{f}{S}$ coincide on
	$2^{n-2d}\binom{2d}{d}$ elements.
	By construction, $b$ is not among the elements for which $M\cdot b$ has equal Hamming weight in its first $d$ and last $d$ coordinates. 
	Therefore, $b$ does not belong to the subset where $\wt{f}$ and $\wt{\alter{f}{S}}$ take the same value (as detailed in the proof of Proposition~\ref{prop:PerturbationSmallSize}). 
	Consequently, all Walsh coefficients that coincide for $f$ and $\alter{f}{S}$ are zeros.
	
	Finally, we show that, for $(d,n)\ne(1,2)$, these zeros are the only ones in the Walsh spectrum of $\alter{f}{S}$. 
	For any $a\neq b$ where the Walsh coefficients of $f$ and
	$\alter{f}{S}$ differ, we have $\wt{f}(a)=0$, hence
	$\wt{\alter{f}{S}}(a)\neq 0$.
	It only remains to consider the case $a=b$.
	From Proposition~\ref{prop:alteredWalsh}, the absolute difference between $\wt{\alter{f}{S}}(a)$ and $\wt{f}(a)$ is at most $2|S|=4d$. 
	Since $d\leq n/2$ and $(d,n)\ne(1,2)$, we have
	$4d\leq 2n<2^n$.
	Therefore, $\wt{\alter{f}{S}}(b)\ne 0$, and we conclude that
	\[
	|\Wsupp{\alter{f}{S}}| = 2^n-2^{n-2d}\binom{2d}{d}.
	\]
\end{proof}



\begin{remark}
	The remaining case $(d,n)=(1,2)$ satisfies
	$b \notin \Wsupp{\alter{f}{S}}$,
	which yields a Walsh support of size
	\[
	2^n-2^{n-2d}\binom{2d}{d}-1=1.
	\]
	Hence, $\alter{f}{S}$ is an affine function.
\end{remark}

For the first few values of $d$, this construction produces the following Walsh support sizes: 
$2^{n-1}$ for $n>2$, $10\cdot 2^{n-4}$, $44\cdot 2^{n-6}$, $186\cdot 2^{n-8}$, and $772\cdot 2^{n-10}$.





\subsection{Altering majority functions}\label{subsec:altmaj}

We study the perturbations of the $(2t+1)$-variable majority function when the modification set $S$ consists of opposite pairs of inputs. 
This setting is particularly interesting, as it allows us to analyze how symmetric alterations affect the highly structured Walsh spectrum of the majority function.

\begin{proposition}[Altered majorities and included Walsh supports]\label{prop:majContain}
	Let $t \in \N$, $t>1$, and let $\maj{2t+1}$ denote the $(2t+1)$-variable majority function. 
	Let $r \in \N$ with $r \le 2^{2t}$, and let $u_1,\ldots,u_r$ be $r$ distinct vectors of $\F_2^{2t+1}$ satisfying $0 \le \w(u_i) \le t$ for all $i \in [1,r]$. 
	For each $i$, define $v_i = u_i + 1_{2t+1}$, and set 
	\[
	U = \{u_i \mid i \in [1,r]\}, \qquad 
	V = \{v_i \mid i \in [1,r]\}, \qquad 
	S = U \cup V.
	\]
	
	Then the following properties hold for the Walsh support of $\alter{\maj{2t+1}}{S}$:
	\begin{enumerate}
		\item $\Wsupp{\alter{\maj{2t+1}}{S}}
		\subseteq \Wsupp{\maj{2t+1}}$;
		\item $|\Wsupp{\alter{\maj{2t+1}}{S}}| \le 2^{2t}$;
		\item if $r < \binom{t-1}{\lfloor (t-1)/2 \rfloor}$, then $\Wsupp{\alter{\maj{2t+1}}{S}} = \Wsupp{\maj{2t+1}}$;
		\item if $r = \binom{t-1}{\lfloor (t-1)/2 \rfloor}$, there exist sets $S$ such that $\Wsupp{\alter{\maj{2t+1}}{S}} \subsetneq \Wsupp{\maj{2t+1}}$.
	\end{enumerate}
\end{proposition}

\begin{proof}
	
	\begin{enumerate}
		\item For simplicity, denote $\maj{2t+1}$ by $f$. 
		By definition, $U\subseteq\supp(f+1)$ and
		$V\subseteq\supp(f)$; hence, from Proposition~\ref{prop:alteredWalshBalanced}, we have:
		\[
		\wt{\alter{f}{S}}(a)=\wt{f}(a)
		\quad \Longleftrightarrow \quad 
		\sum_{u\in U} (-1)^{a \cdot u} = \sum_{v\in V} (-1)^{a \cdot v}.
		\]
		Consider any element $b$ of even Hamming weight. Then:
		\[
		\sum_{v\in V} (-1)^{b \cdot v}
		= \sum_{u\in U} (-1)^{b \cdot (u+1_{2t+1})}
		= \sum_{u\in U} (-1)^{b \cdot u + \w(b)}
		= \sum_{u\in U} (-1)^{b \cdot u}.
		\]
		Therefore, for all $b \in \F_2^{2t+1}$ such that $\w(b)$ is even, we have $\wt{f}(b)=\wt{\alter{f}{S}}(b)$.  
		By Property~\ref{prop:usualFunctions}, the Walsh support of $f$ consists of all vectors of odd Hamming weight. Consequently,
		\[
		\Wsupp{\alter{f}{S}} \subseteq \{a \in \F_2^{2t+1} \mid \w(a) \equiv 1 \ (\mathrm{mod}\ 2)\}
		= \Wsupp{f},
		\]
		which establishes that $\Wsupp{\alter{\maj{2t+1}}{S}} \subseteq \Wsupp{\maj{2t+1}}$.
		
		\item From Property~\ref{prop:usualFunctions}, we have:
		\[
		|\Wsupp{\maj{2t+1}}| = |\{a \in \F_2^{2t+1} \mid \w(a) \equiv 1 \ (\mathrm{mod}\ 2)\}| = 2^{2t}.
		\]
		Using Item~1, since $\Wsupp{\alter{\maj{2t+1}}{S}} \subseteq \Wsupp{\maj{2t+1}}$, it follows that 
		$|\Wsupp{\alter{\maj{2t+1}}{S}}| \le 2^{2t}$.
		
		\item By construction of $U$ and $V$, all vectors of even Hamming weight are absent from the Walsh supports of both $\maj{2t+1}$ and $\alter{\maj{2t+1}}{S}$. 
		Hence, a difference between the two supports can only arise if there exists a vector $b$ of odd Hamming weight such that $\wt{\alter{\maj{2t+1}}{S}}(b)=0$.  
		From Proposition~\ref{prop:alteredWalshBalanced}, this occurs if and only if:
		\[
		0 = \wt{\maj{2t+1}}(b) - 2 \left(\sum_{u \in U} (-1)^{b\cdot u} - \sum_{v \in V} (-1)^{b\cdot v}\right).
		\]
		Using $v_i = u_i + 1_{2t+1}$, we can rewrite this equality for any $b$ of odd weight as:
		\begin{align*}
		\wt{\maj{2t+1}}(b)
		&= 2 \left(\sum_{u \in U} (-1)^{b\cdot u} - \sum_{v \in V} (-1)^{b\cdot v}\right)
		= 2 \left(\sum_{u \in U} (-1)^{b\cdot u} - \sum_{u \in U} (-1)^{b\cdot u + b\cdot 1_{2t+1}}\right)\\
		&= 4 \sum_{u \in U} (-1)^{b\cdot u}.
		\end{align*}
		
		We now determine the smallest nonzero absolute value of the Walsh spectrum of the majority function. 
		From Property~\ref{prop:usualFunctions},
		\[
		\wt{\maj{2t+1}}(b) = (-1)^s 2 \binom{2t}{t} \binom{t}{s} \binom{2t}{2s}^{-1},
		\qquad \text{where } s = (\w(b)-1)/2.
		\]
		We show that the minimum is attained for $s = \lfloor (t+1)/2 \rfloor$. 
		Let $R_s = 2(-1)^s \binom{t}{s} \binom{2t}{t} \binom{2t}{2s}^{-1}$. 
		We show that $|R_s|$ decreases for $s \in [0,(t-1)/2]$:
		\begin{align*}
		\frac{|R_{s+1}|}{|R_s|}
		&= \frac{\binom{t}{s+1}\binom{2t}{2s}}
		{\binom{t}{s}\binom{2t}{2s+2}}\\
		&= \frac{\binom{t}{s}\binom{2t}{2s}\frac{t-s}{s+1}}
		{\binom{t}{s}\binom{2t}{2s}
			\frac{(2t-2s-1)(2t-2s)}{(2s+2)(2s+1)}}\\
		&= \frac{t-s}{s+1}
		\frac{2(s+1)}{2t-2s-1}
		\frac{2s+1}{2(t-s)}
		= \frac{2s+1}{2t-2s-1}.
		\end{align*}
		Since $s \le (t-1)/2$, we have $4s \le 2t-2$, that is $2s+1 \le 2t-2s-1$, hence $|R_{s+1}| \le |R_s|$. 
		Moreover, by the symmetry $\binom{n}{k}=\binom{n}{n-k}$, $|R_s|=|R_{t-s}|$. 
		The minimum absolute value is thus attained for
		$s=\lfloor t/2\rfloor$ and $s=\lceil t/2\rceil$.
		
		Therefore, for any $b$ of odd Hamming weight, the minimum absolute value of the Walsh transform is
		\[
		\min |\wt{\maj{2t+1}}(b)| =
		\begin{cases}
		2 \binom{2t}{t} \binom{t}{(t+1)/2} \binom{2t}{t+1}^{-1}, & \text{if $t$ is odd}, \\[4pt]
		2 \binom{t}{t/2} = 4 \binom{t-1}{t/2}, & \text{if $t$ is even}.
		\end{cases}
		\]
		For $t$ odd, writing $t=2t'+1$ yields
		\begin{align*}
		2 \binom{2t}{t} \binom{t}{(t+1)/2} \binom{2t}{t+1}^{-1}
		&= 2 \binom{t}{(t+1)/2} \frac{t+1}{t}
		= 2 \binom{2t'+1}{t'+1} \frac{2t'+2}{2t'+1} \\
		&= 4 \frac{(2t'+1)!}{(t'+1)! t'!} \frac{t'+1}{2t'+1}
		= 4 \frac{(2t')!}{t'! t'!}
		= 4 \binom{2t'}{t'} 
		= 4 \binom{t-1}{(t-1)/2}.
		\end{align*}
		Thus, when $r < \binom{t-1}{\lfloor(t-1)/2\rfloor}$, we have
		\[
		4 \big|\sum_{u \in U} (-1)^{b\cdot u}\big| < |\wt{\maj{2t+1}}(b)|
		\quad \text{for all $b$ of odd weight},
		\]
		implying $\wt{\alter{\maj{2t+1}}{S}}(b) \ne 0$ and 
		$\Wsupp{\alter{\maj{2t+1}}{S}} = \Wsupp{\maj{2t+1}}$.
		
		
		
		\item For the boundary case
		$r = \binom{t-1}{\lfloor (t-1)/2 \rfloor}$,
		let $b$ be a vector of weight $2\lfloor t/2 \rfloor+1$.
		If
		$\wt{\maj{2t+1}}(b) = 4 \sum_{u \in U} (-1)^{b\cdot u}$,
		then $\wt{\alter{\maj{2t+1}}{S}}(b)=0$, which implies
		$\Wsupp{\alter{\maj{2t+1}}{S}} \subsetneq \Wsupp{\maj{2t+1}}$.
		Since $r=|U|=|\wt{\maj{2t+1}}(b)|/4$, the equality above
		holds if and only if all elements of $U$ lie in the orthogonal
		of $b$ when $\wt{\maj{2t+1}}(b)>0$, or none of them do
		when $\wt{\maj{2t+1}}(b)<0$.
		
		Since $b$ has Hamming weight $2\lfloor t/2 \rfloor+1$
		and length $2t+1$, there are
		$2t-2\lfloor t/2 \rfloor\geq t$ coordinates outside its support.
		We select $t-1$ of these coordinates and consider all vectors
		of weight $\lfloor(t-1)/2\rfloor$ supported on these coordinates.
		This gives a set of $\binom{t-1}{\lfloor(t-1)/2\rfloor}$
		distinct vectors.
		
		When $\wt{\maj{2t+1}}(b)>0$, we take $U$ to be this set.
		Otherwise, we fix an index $j\in\supp(b)$ and add the canonical
		basis vector $e_j$ to each of these vectors to obtain $U$.
		In both cases, the elements of $U$ are distinct, have Hamming
		weight at most $t$, and satisfy the required scalar product
		condition. Hence, $\wt{\alter{\maj{2t+1}}{S}}(b)=0$.
		
	\end{enumerate}
	
\end{proof}

The results obtained in this section highlight how controlled perturbations of Boolean functions can shape the structure and size of their Walsh supports. 
Since the distribution of Walsh zeros directly influences the resilience order, these constructions naturally motivate a broader analysis of resilience itself. 
In the next section, we generalize this notion by defining extended resilience measures that remain invariant under extended affine equivalence.

\section{Extended resilience}\label{sec:Eres}


In this section, we generalize the classical notion of resilience
by considering the minimum and maximum resilience attainable
within the EA class of a Boolean function.
These two parameters are invariant under extended affine equivalence.
We focus on the maximum, which allows us to study resilience
alongside other affine-invariant cryptographic properties,
such as nonlinearity, algebraic degree, and algebraic immunity.

\subsection{Definitions and first properties}

We first introduce the two generalized versions of resilience, corresponding respectively to the minimum and maximum resilience orders achievable within an EA class.

\begin{definition}[Extended resilience]\label{def:eres}
	Let $n\in \N^*$ and $f\in \BN$.  
	We define:
	\[
	\eres(f)=\min\{\res(g)\mid g \EAe f\}, \qquad 
	\Eres(f)=\max\{\res(g)\mid g \EAe f\}.
	\]
\end{definition}

We focus on $\Eres(f)$, since $\eres(f)$ is always $-\infty$: every Walsh support is non-empty, and by Property~\ref{prop:affinewalsh} there always exists an EA-equivalent function with a nonzero coefficient at $0_n$, \ie of resilience order $-\infty$.

\begin{remark}
	If we restrict $\eres$ to affine equivalence (instead of extended affine), it still provides little information on $f$. 
	In this case, only two outcomes occur:
	$\eres(f)=0$ when the function is balanced (see~\cite{DCC:DupMeaRos23}, Lemma~$4$), $\eres(f)=-\infty$ otherwise. 
	
\end{remark}

The notion of $\Eres$ provides more information on $f$.
Using known properties of Boolean functions, we can already
derive several results characterizing extreme and typical cases.


\begin{proposition}[Basic properties of the extended resilience]\label{prop:prelim}
	For all $f\in \BN$:
	\begin{enumerate}
		\item $-\infty \le \Eres(f)\le n-1$;
		\item $\Eres(f)=-\infty$ if and only if $\Wsupp{f}=\F_2^n$;
		\item $\Eres(f)=n-1$ if and only if $f$ is affine;
		\item if some EA-equivalent function is balanced, then $0\le \Eres(f)\le n-1$;
		\item if $|\Wsupp{f}|=2^n-1$, then $\Eres(f)=0$.
	\end{enumerate}
\end{proposition}

\begin{proof}
	\begin{enumerate}
		\item There exist only Boolean functions of resilience order $-\infty$ and any value $t$ belonging to $[0,n-1]$, then these bounds apply to the extended resilience. 
		
		\item A function with full Walsh support, $\Wsupp{f}=\F_2^n$ is such that no element in the Walsh transform is null, and this property holds for any EA equivalent function by Property~\ref{prop:affinewalsh}. 
		Accordingly, all functions in this EA equivalent class have resilience order $-\infty$ (using the relation between resilience and the zeroes in the Walsh transform, Property~\ref{prop:wtandres}), hence $\Eres(f)=-\infty$. 
		
		For the reverse direction, if $\Eres(f)=-\infty$, it implies that there exists no function $g$ EA equivalent to $f$ that is balanced. 
		Using Property~\ref{prop:affinewalsh} it implies there is no $0$ in the Walsh transform of $f$, that is $\Wsupp{f}=\F_2^n$.
		
		\item The unique $n$-variable Boolean functions satisfying $\res(f)=n-1$ are the two affine symmetric functions $\sigma_1=\sum_{i=1}^n x_i$ and $1+\sigma_1$. 
		Accordingly, the functions such that $\Eres(f)=n-1$ are exactly the functions in the EA equivalent class of $\sigma_1$, that is, all the affine functions.
		
		\item If there exists a balanced function $g$ in the class of $f$ then $\res(g)\ge 0$ and by definition $\Eres(f)\ge \Eres(g)\ge 0$. From item $1$ we know that $\Eres(f) \le n-1$.

		\item Using items $1$ and $2$, we know that $|\Wsupp{f}|=2^n-1$ implies $0\le \Eres(f)\le n-1$. 
		Then, since $f$ has only one Walsh zero, using Property~\ref{prop:affinewalsh}, for any EA equivalent function $g$ either this zero is in $0_n$ and the function is of resilience order $0$ (there are no more zeros to have an higher resilience, Property~\ref{prop:wtandres}), or the zero is somewhere else and the function has resilience order $-\infty$. 
		Without loss of generality, if the Walsh zero of $f$ is in $a$, then $g(x)=f(x)+a\cdot x$ is $0$-resilient by applying Property~\ref{prop:affinewalsh}.
		Accordingly, $\Eres(f)=0$.

	\end{enumerate}	
	
\end{proof}


\subsection{Bounds from the Walsh support size}

The size of the Walsh support already constrains the maximum possible extended resilience. 
The following bound links the number of Walsh zeros to $\Eres(f)$.

\begin{proposition}[Bound from the support size]\label{prop:WalshSuppSize}
	Let $n\in \mathbb{N}^*$ and $f\in \mathcal{B}_n$ and $\Wsupp{f}\ne \F_2^n$.  
	Let 
	\[
	d=\max\left\{d\in[0,n-1]\ \middle|\
	\sum_{i=0}^{d}\binom{n}{i}
	\leq 2^n-|\Wsupp{f}|\right\}.		
	\]
	Then $\Eres(f)\le d$.
\end{proposition}

\begin{proof}
	The number $2^n - |\Wsupp{f}|$ corresponds to the number of zeroes in the Walsh support of $f$, which is an invariant of the EA class (by Property~\ref{prop:affinewalsh}). 
	A function of resilience order $d$ must have zeros on all vectors of Hamming weight $\le d$.
	By definition, $d$ is the largest radius of a Hamming ball
	whose cardinality does not exceed the number of Walsh zeros, hence, $\Eres(f)\le d$.
	
\end{proof}

\begin{example}
	The Boolean function in six variables
	\[
	f=x_1x_3x_6+x_1x_2x_4x_6+x_1x_2x_3x_5+x_3x_5+x_2x_4
	\]
	has exactly $20$ Walsh zeros, which affinely span
	$\F_2^6$. Consequently, $\Eres(f)=1$, attaining
	the bound of Proposition~\ref{prop:WalshSuppSize}.
\end{example}

Proposition~\ref{prop:WalshSuppSize} is sufficient to determine the extended resilience of functions with almost full Walsh support.

\begin{corollary}[Almost full support and extended resilience]\label{cor:eres0}
	Let $n \in \N^*$ and $f\in \BN$, if $|\Wsupp{f}|\in [2^n-n,2^n-1]$ then $\Eres(f)=0$.
\end{corollary}

\begin{proof}
	From Proposition~\ref{prop:WalshSuppSize}, such functions satisfy $d=0$, implying $\Eres(f)\le 0$. 
	Since the Walsh support is not full, Proposition~\ref{prop:prelim} ensures $\Eres(f)\ge 0$, and equality follows.
\end{proof}

\begin{remark}
	Using Corollary~\ref{cor:eres0} and the characterization of the cardinality of the Walsh support from~\cite{CCDS:JauMea26} (Theorem $5$) we can exhibit some cases of functions with extended resilience $0$. 
	For $n=1$ all functions are affine, then $\Eres(f)=0$ by the third item of Proposition~\ref{prop:prelim}. 
	For $n\in [2,4]$ there exist no Walsh support of cardinal in the range $[2^n-n,2^n-1]$ (Theorem $5$ in~\cite{CCDS:JauMea26}). 
	From the same theorem, for $n=5$ there exist supports of size $28$ and for $n=6$ there exist supports of size in the range $[58,62]$, and for any $n\ge 7$ there are functions for all the sizes in the range $[2^n-n,2^n-1]$. 
	These results give examples of functions of extended resilience $0$ for any $n$ greater than $4$.
	
\end{remark}

\subsection{Bounds from the geometry of the Walsh support}

The geometry of the Walsh support provides additional insight into the structure of the EA class. 
In~\cite{DCC:DupMeaRos23} Theorem $4$, the authors prove that all functions affine equivalent to $\maj{n}$  (for odd $n$) have resilience order $0$. 
This results from the fact that the Walsh support of $\maj{n}$ is an affine subspace of dimension $n-1$. We show below that no EA-equivalent function can have a higher
resilience order, and generalize this result to other families
of functions. 
We bound $\Eres(f)$ in terms of the largest affine subspace contained in $\Wsupp{f}$.

\begin{proposition}\label{prop:vectspace}
	Let $n \in \N^*$ and $f\in \BN$, let $t=\max\{\dim A \mid A \subseteq \Wsupp{f}, A \text{ is an affine space} \}$, then the following holds:
	\[\Eres(f)\le n-t-1.\]	
\end{proposition}

\begin{proof}
	
	Using Property~\ref{prop:affinewalsh} if an affine space of dimension $t$ belongs to $\Wsupp{f}$ then there is an affine space of dimension $t$ in the Walsh support of $g$ for any $g$ EA equivalent to $f$. 
	
	Let $B$ be this affine space included in $\Wsupp{g}$, it can be written as the solution set of a full rank linear system $\matW x=c$ where $\matW\in \F_2^{n-t \times n}$ and $\rank(\matW)=n-t$. 
	We can interpret $\matW$ as a parity-check matrix of a binary linear code, hence $B$ is the syndrome class $\{x \mid \matW x=c\}$. 
	Since every syndrome has a representative of Hamming weight at most $\rank(\matW)=n-t$, we have:
	\[
	\min\{k\mid B\cap \Ekn{k}{n}\neq\emptyset\}\leq n-t.
	\]
	Thus, $g$ has a nonzero Walsh coefficient of Hamming weight
	at most $n-t$, implying $\res(g)\leq n-t-1$.
	Since this argument holds for any $g$ EA-equivalent to $f$,
	we conclude $\Eres(f)\leq n-t-1$.
	
\end{proof}



Proposition~\ref{prop:vectspace} generalizes the geometric
argument of Theorem~4 in~\cite{DCC:DupMeaRos23} to arbitrary
Walsh supports containing an affine space.

\begin{remark}[Tightness and examples]
	The bound is tight when $\Wsupp{f}$ is itself an affine flat of dimension $t<n$.  
	This is the case, for instance, for direct sums of a linear function on $\ell\ge 1$ variables with any function on $r$ variables having full Walsh support:  
	the resulting $(r+\ell)$-variable function satisfies $\Eres(f)=\ell-1$.  
	Similarly, for odd $n$, the majority function $\maj{n}$ has an affine support of dimension $n-1$, yielding $\Eres(\maj{n})=0$ in agreement with~\cite{DCC:DupMeaRos23}. 
	For bounds on the algebraic immunity of direct sums
	and conditions under which these bounds are tight,
	we refer to~\cite{INDO:BraPre05,IEEE:CarMea21,DAM:Meaux22}.
\end{remark}

Finally, we show that certain structural configurations of the co-support guarantee a minimal extended resilience.

\begin{proposition}\label{prop:base}
	Let $n \in \N^*$ and $f\in \BN$, and assume that $0_n,b_1,\dots,b_n \notin \Wsupp{f}$ with $\rank(b_1,\dots,b_n)=n$. 
	Then $\Eres(f)\ge 1$.
\end{proposition}

\begin{proof}
	
	Let $L$ be the linear automorphism defined by $L(\vece_i)=b_i$ for all $i \in [1,n]$, where $\vece_i$ denotes the $i$-th canonical vector. 
	We denote by $M$ the automorphism $M=L^{T^{-1}}$ where $T$ denotes the adjoint operator and consider the EA equivalent function $g(x)=f(M(x))$.
	By Property~\ref{prop:affinewalsh} we deduce $\Wsupp{g}=M^T(\Wsupp{f})=L^{-1}(\Wsupp{f})$. 
	Thus, $\wt{g}(0_n)=\wt{f}(0_n)=0$ and for all $i\in [1,n]$ $\wt{g}(\vece_i)=\wt{f}(b_i)=0$, implying $\res(g)\ge 1$ and therefore $\Eres(f)\ge 1$.
\end{proof}

More generally, by Property~\ref{prop:affinewalsh},
$\Eres(f)\geq k$ if and only if the Walsh co-support of $f$
contains an affine image of the Hamming ball of radius $k$
centered at $0_n$.
In particular, $\Eres(f)\geq 1$ if and only if the Walsh
co-support affinely spans $\F_2^n$.
This latter condition can be checked by a rank computation.

Applying Proposition~\ref{prop:base} to the altered majorities of Proposition~\ref{prop:majContain} immediately yields the following consequence.



\begin{corollary}[$1-\Eres$ altered majorities]
	Every Boolean function $f$ constructed in Item 4 of
	Proposition~\ref{prop:majContain} with a strictly smaller
	Walsh support than $\maj{2t+1}$ satisfies $\Eres(f)=1$.
\end{corollary}

\begin{proof}
	By Proposition~\ref{prop:majContain}, all even-weight
	vectors remain outside the Walsh support, yielding an
	$(n-1)$-dimensional vector space in the Walsh co-support.
	Moreover, Item 4 guarantees the existence of an additional
	odd-weight Walsh zero.
	A basis of this vector space together with this additional
	vector forms a basis of $\F_2^n$.
	Hence, Proposition~\ref{prop:base} yields $\Eres(f)\geq1$.
	
	\medskip	
	
	We now show that $\Eres(f)\leq1$.
	At the alteration threshold
	$r=\binom{t-1}{\lfloor(t-1)/2\rfloor}$,
	the cancellation of a Walsh coefficient indexed by an
	odd-weight vector $b$ requires all scalar products
	$b\cdot u$, for $u\in U$, to be equal.
	Thus, for any two distinct elements $u,v\in U$,
	the affine space
	\[
	A=\{b\in\F_2^n\mid b\cdot 1_n=1,\
	b\cdot(u+v)=1\}
	\]
	is entirely contained in $\Wsupp{f}$.
	Since $u$ and $v$ are distinct and have Hamming weight
	at most $t$, their sum is neither $0_n$ nor $1_n$.
	Hence, $A$ has dimension $n-2$, and
	Proposition~\ref{prop:vectspace} yields $\Eres(f)\leq1$.
	
	For $t=2$, we have $U=\{u\}$, and the only Walsh coefficients
	of minimum nonzero absolute value are those indexed by vectors
	$b$ of Hamming weight three, with $\wt{\maj{5}}(b)=-4$.
	Their cancellation requires $b\cdot u=1$, which also implies
	$u\neq 0_n$.
	Therefore, the affine space
	\[
	A=\{b\in\F_2^n\mid b\cdot 1_n=1,\ b\cdot u=0\}
	\]
	is contained in $\Wsupp{f}$.
	Since $u\notin\{0_n,1_n\}$, this space also has dimension $n-2$,
	and Proposition~\ref{prop:vectspace} yields $\Eres(f)\leq 1$.
	
\end{proof}

\begin{example}
	For $n=7$, choosing $U=\{0_7,e_1+e_2+e_3\}$
	in Proposition~\ref{prop:majContain} yields a function
	$f$ satisfying $\AI(f)=4$, $\Eres(f)=1$,
	and $\degg(f)=5$.
	Thus, the alteration preserves the optimal algebraic
	immunity of the majority function while increasing
	its extended resilience.
\end{example}


These results show that the extended resilience of the majority
function can already be increased with the minimum number of
alterations required to modify its Walsh support. To increase extended resilience further, we need to consider
larger values of $r$.
More generally, well-chosen alterations provide a constructive
way to control the geometry of the Walsh co-support and achieve
higher values of extended resilience.
For instance, taking $U$ as the set of all odd-weight vectors
of weight at most $t$ yields the parity function, whose extended
resilience is $2t$.
This approach opens up possibilities for constructing functions
combining high extended resilience and high algebraic immunity.

\begin{example}
	For $n=5$, choosing $U=\{e_1,e_2,e_1+e_2\}$
	in Proposition~\ref{prop:majContain} yields a function
	$f$ whose Walsh support is an affine flat of dimension
	two. Consequently, $\Eres(f)=2$.
\end{example}

\section{Conclusion and open questions}

The first part of this work focused on the construction of Boolean 
functions through targeted alterations of known functions and the 
study of their Walsh supports. 
By analyzing how modifications on small subsets or affine spaces 
affect the spectral distribution, we characterized several classes 
of functions with controlled Walsh supports and co-supports, 
including those derived from linear and majority functions. 
These constructions highlight the connection between local 
truth-table perturbations and global spectral properties, providing 
explicit examples of functions with non-flat and structured Walsh 
supports.

In the second part, we introduced the notion of extended resilience, 
an extended affine invariant generalization of classical resilience, 
and established properties and bounds linking it to the size and 
geometry of the Walsh support. 
We showed that the dimension of affine subspaces contained in the 
support constrains the achievable extended resilience, and that
the alterations of majority functions studied in the first part
allow us to increase their extended resilience.

\medskip

\medskip

A central question arising from this work is whether one can
systematically combine the techniques developed here to construct
Boolean functions with both high algebraic immunity and high
extended resilience, or, conversely, how to modify AI-optimal
functions to increase their extended resilience while preserving
their optimal algebraic immunity.
The impact of truth-table alterations on algebraic immunity has
been studied in~\cite{IEEE:MesTan21}, but the bounds obtained
do not guarantee the preservation of optimal algebraic immunity.
Secondary constructions preserving optimal algebraic immunity
have been proposed in~\cite{IEEE:LiQQFLX08,IEICE:LiKanFut11},
where the choice of the altered points is subject to matrix
invertibility conditions.
The difficulty is then to satisfy these conditions while also
imposing the cancellation of specific Walsh coefficients.
Combining these two approaches could open new directions for
the construction of Boolean functions achieving better
trade-offs between algebraic immunity and resilience.

One of the main motivations for studying extended resilience
is the existence problem for dahus introduced
in~\cite{DCC:DupMeaRos23}.
Recall that a dahu in $n$ variables, for $n\geq 3$,
is a Boolean function $f$ satisfying
\[
\AI(f)=\lceil n/2\rceil
\quad\text{and}\quad
\res(f)=n-\lceil n/2\rceil-1.
\]
By Siegenthaler's bound, such a function has algebraic degree
$\lceil n/2\rceil$.
Since this degree is preserved under EA equivalence, the same
bound implies that
\[
\AI(f)=\lceil n/2\rceil
\quad\text{and}\quad
\Eres(f)=n-\lceil n/2\rceil-1.
\]

Conversely, while algebraic immunity is invariant under affine
equivalence, its value can vary by at most one within an EA class.
Hence, any Boolean function $f$ satisfying
\[
\AI(f)=\lceil n/2\rceil
\quad\text{and}\quad
\Eres(f)=n-\lceil n/2\rceil-1
\]
is EA-equivalent to either a dahu or what we call a quasi-dahu,
that is, a Boolean function $g$ satisfying
\[
\AI(g)=\lceil n/2\rceil-1
\quad\text{and}\quad
\res(g)=n-\lceil n/2\rceil-1.
\]
From a geometric viewpoint, finding AI-optimal functions whose
Walsh co-support contains an affine image of a Hamming ball of
radius $n-\lceil n/2\rceil-1$ would guarantee the existence of
dahus or quasi-dahus.
If the image is linear, rather than affine, optimal algebraic
immunity is preserved and a dahu is obtained.
More generally, determining the largest radius of a Hamming
ball whose affine image is contained in the Walsh co-support
amounts to computing extended resilience.
Developing efficient algorithms for this problem and
characterizing the structures allowing large radii are
interesting directions for future work.

While the existence of dahus and the accessibility of all
admissible algebraic immunity-resilience trade-offs have been
established up to $n=12$ in~\cite{DCC:DupMeaRos23}, the existence
of dahus in arbitrary dimensions remains an open problem.
We believe that a deeper understanding of the geometry of the
Walsh support, and of how to control it through truth-table
alterations, may reveal structural conditions governing the
existence or impossibility of dahus and provide new tools towards
resolving the conjectures $C_1$ to $C_\infty$.

\section{Acknowledgments} 
The author was funded by the European Research Council (\textsf{ERC}) under the Advanced Grant program (reference number: 787390).

\bibliography{add}
\bibliographystyle{alpha}


\end{document}